%% file: main.tex
\documentclass[conference]{IEEEtran}
\IEEEoverridecommandlockouts

\usepackage{cite}
\usepackage{amsmath,amssymb,amsfonts}
\usepackage{graphicx}
\usepackage{textcomp}
\usepackage{xcolor}
\usepackage[table]{xcolor}
\usepackage[most]{tcolorbox}
\def\BibTeX{{\rm B\kern-.05em{\sc i\kern-.025em b}\kern-.08em
    T\kern-.1667em\lower.7ex\hbox{E}\kern-.125emX}}

\usepackage{amsmath,amsfonts}
\usepackage{algorithmic}
\usepackage{algorithm}
\usepackage{array}
\usepackage{listings}
\usepackage{xcolor}
\usepackage[table,xcdraw]{xcolor}
\usepackage[normalem]{ulem}
\useunder{\uline}{\ul}{}
\lstdefinestyle{myStyle}{
    backgroundcolor=\color{yellow},
    commentstyle=\color{green},
    keywordstyle=\color{blue},
    numberstyle=\tiny\color{gray},
    basicstyle=\ttfamily\footnotesize,
    breaklines=true,
    numbers=left
}
\lstdefinelanguage{json}{
backgroundcolor=\color{yellow},
    commentstyle=\color{green},
    keywordstyle=\color{blue},
    numberstyle=\tiny\color{gray},
    basicstyle=\ttfamily\footnotesize,
    breaklines=true,
    numbers=left
}
\usepackage[caption=false,font=normalsize,labelfont=sf,textfont=sf]{subfig}
\usepackage{textcomp}
\usepackage{stfloats}
\usepackage{url}
\usepackage{verbatim}
\usepackage{graphicx}
\usepackage{siunitx}
\usepackage{pifont}
\usepackage{orcidlink}
\usepackage{cite}
\usepackage{tcolorbox}
 \usepackage{booktabs}
 \usepackage{multirow}

\usepackage{mdframed}
\usepackage[table]{xcolor}  
\usepackage{colortbl} 
\definecolor{otherColor}{HTML}{D9DBFC}
\usepackage{graphicx}
\usepackage{subcaption}
\usepackage[font=normal,labelfont=bf,labelsep=colon]{caption}
\usepackage{fancybox}
\usepackage{tikz}
\usepackage{listings}
\newcommand*\circled[1]{\tikz[baseline=(char.base)]{\node[shape=circle,fill,inner sep=1pt] (char) {\textcolor{white}{#1}};}}
\newcommand{\myboxnew}[4]{
    \begin{figure}[!tbh]
        \centering
    \begin{tikzpicture}
        \node[anchor=text,text width=\columnwidth-.6cm, draw, rounded corners, line width=1pt, fill=#3, inner sep=1mm] (big) {\\#4};
        \node[draw, rounded corners, line width=.2pt, fill=#2, anchor=west, xshift=2mm] (small) at (big.north west) {#1};
    \end{tikzpicture}
    \end{figure}
}
\usepackage{array}
\usepackage{makecell} 
\usepackage{tabularx}
\usepackage{xcolor}
\usepackage{moresize}
\usepackage{listings}
\usepackage{tcolorbox}
\usepackage{enumitem}

\definecolor{listinggray}{RGB}{245,245,245}
\definecolor{listingrule}{RGB}{200,200,200}
\definecolor{listingnum}{RGB}{120,120,120}
\definecolor{listingkw}{RGB}{0,92,175}

\lstdefinelanguage{Pseudo}{
  morekeywords={while,end,record,sleep},
  sensitive=true
}

\lstdefinestyle{pseudocode}{
  language=Pseudo,
  basicstyle=\ttfamily\footnotesize,
  keywordstyle=\color{listingkw}\bfseries,
  backgroundcolor=\color{listinggray},
  frame=single,
  rulecolor=\color{listingrule},
  numbers=left,
  numberstyle=\scriptsize\color{listingnum},
  stepnumber=1,
  numbersep=8pt,
  showstringspaces=false,
  showspaces=false,
  showtabs=false,
  keepspaces=true,
  columns=fullflexible,
  breaklines=true,
  breakatwhitespace=false,
  tabsize=2,
  captionpos=t,
  xleftmargin=6pt,
  xrightmargin=3pt,
  aboveskip=4pt,
  belowskip=4pt
}
\newcolumntype{Y}{>{\raggedright\arraybackslash}X}

\usepackage[normalem]{ulem}
\NewDocumentCommand{\DeepUL}{O{0.85ex} O{0.3ex} m}{%
  {\begingroup
   \renewcommand\ULdepth{#1}%
   \renewcommand\ULthickness{#2}%
   \uline{#3}%
   \endgroup}%
}

\lstdefinestyle{jsontemplate}{
  basicstyle=\ttfamily\scriptsize,
  breaklines=true,
  frame=none,
  backgroundcolor=\color{white},
  columns=fullflexible,
  keepspaces=true
}

\newtcolorbox{myboxcode}[3]{
  enhanced,
  colback=#3,
  colframe=black,
  boxrule=1pt,
  rounded corners,
  arc=3pt,
  left=3pt, right=3pt, top=8pt, bottom=3pt,
  attach boxed title to top left={xshift=5mm, yshift=-\tcboxedtitleheight/2},
  boxed title style={
    colback=#2,
    colframe=black,
    boxrule=0.5pt,
    rounded corners,
    arc=2pt,
    left=2pt, right=2pt, top=1pt, bottom=1pt
  },
  title={\small #1},
  fonttitle=\bfseries,
  listing only,
  listing options={
    basicstyle=\ttfamily\scriptsize,
    breaklines=true,
    columns=fullflexible,
    keepspaces=true,
    mathescape=false,
    literate={<}{{\textless}}1 {>}{{\textgreater}}1 {_}{{\textunderscore}}1
  }
}

\definecolor{mGreen}{rgb}{0,0.6,0}
\definecolor{mGray}{rgb}{0.5,0.5,0.5}
\definecolor{mPurple}{rgb}{0.58,0,0.82}
\definecolor{backgroundColour}{rgb}{0.95,0.95,0.92}

\lstdefinestyle{CStyle}{
    backgroundcolor=\color{backgroundColour},   
    commentstyle=\color{mGreen},
    keywordstyle=\color{black},
    numberstyle=\tiny\color{mGray},
    stringstyle=\color{mPurple},
    basicstyle=\footnotesize,
    breakatwhitespace=false,         
    breaklines=true,                 
    captionpos=b,                    
    keepspaces=true,                 
    numbers=left,                    
    numbersep=5pt,                  
    showspaces=false,                
    showstringspaces=false,
    showtabs=false,                  
    tabsize=2,
    language=C
}

\definecolor{codepurple}{RGB}{128, 0, 128}   
\definecolor{linebg}{RGB}{235, 235, 235}      

\lstdefinestyle{PurpleStyle}{
    basicstyle=\ttfamily\small\color{codepurple},
    numbers=left,
    numberstyle=\tiny\color{codepurple},
    numbersep=8pt,
    backgroundcolor=\color{white},
    linebackgroundcolor={
        \ifodd\value{lstnumber}\color{white}\else\color{linebg}\fi
    },
    breaklines=true,
    breakatwhitespace=true,
    showstringspaces=false,
    frame=none,
    xleftmargin=2em,
    escapeinside={(*}{*)},
}

\begin{document}

\title{SynForge: Agentic AI-assisted Secured High-Level Synthesis for Integrated Circuits\\
}

\author{\hspace{-1em}
\IEEEauthorblockN{Tishya Sarma Sarkar\orcidlink{0009-0000-1834-1303}, Upasana Mandal\orcidlink{0009-0006-0106-3638}, Sarani Bhattacharya\orcidlink{0000-0002-4190-2671}, Debdeep Mukhopadhyay\orcidlink{0000-0002-6499-8346}}

\IEEEauthorblockA{
Department of Computer Science and Engineering, \\ Indian Institute of Technology, Kharagpur, India \\
\{\href{mailto:tishya@kgpian.iitkgp.ac.in} {tishya}, \href{mailto:mandal.up98@kgpian.iitkgp.ac.in} {mandal.up98}\}{@kgpian.iitkgp.ac.in}, \{\href{mailto:sarani@cse.iitkgp.ac.in}{sarani}, \href{mailto:debdeep@cse.iitkgp.ac.in}{debdeep}\}{@cse.iitkgp.ac.in}
}
}


\maketitle

\begin{abstract}
Artificial intelligence (AI)-driven chip design is rapidly emerging as a transformative direction for electronic design automation (EDA). As Moore’s Law slows with the rise of 3D stacking and chiplet designs, AI-driven toolchains are poised to dominate EDA, thereby limiting manual input to specialized expertise. Recent advances in large language models (LLMs) have further accelerated interest in automating hardware design tasks, particularly hardware description language (HDL) generation. Furthermore, the most concerning challenge is no longer only whether AI can generate HDL codes, but whether the generated designs are reliable, synthesizable, and secure enough for practical deployment. As cryptographic applications are very sensitive to minuscule changes in the circuitry, improper alignment of the designs might lead to unwanted information leakages, otherwise known as side-channel leakages, even in protected designs. In this work, we develop an AI-powered EDA tool, which is capable of generating synthesized gate-level netlists of elaborate hardware designs. So far, state-of-the-art AI-driven EDA tools have been limited to the behavioral HDL stage of IC design. To the best of our knowledge, this is the first tool that covers the synthesis stage of IC design, by generating two different types of netlists: generic gate-level netlists and technology-mapped gate-level netlists by targeting contemporary open-source process design kits (PDKs).

Additionally, a handful of the prevalent tools have considered the security-aware designing aspect, with most of the tools generating vulnerable HDL designs. To address this, our framework generates masking-enabled gate-level netlists through a retrieval augmented generation (RAG) knowledge base and multi-agent pipeline. Specifically, we employ specialized AI agents for security-primitive selection, synthesis planning, and technology mapping. Our RAG knowledge base, curated for side-channel-resistant designs, grounds each stage using security templates and implementation constraints. The agents operate in an iterative generate-check-refine loop, where candidate netlists are validated for structural correctness, masking compliance, and technology compatibility before finalization. This agentic workflow reduces hallucination and enables practical synthesis-ready secure hardware generation.

\end{abstract}

\begin{IEEEkeywords}
Electronic Design Automation (EDA), Artificial Intelligence (AI), Large Language Models (LLM), Retrieval Augmented Generation (RAG), Side-Channel Resistant Hardware Designs, Threshold Implementation
\end{IEEEkeywords}

\section{Introduction}      \label{intro}
\input{introduction}

\section{Preliminaries and Problem Formulation}\label{background}

\input{background}

\section{SynForge: Methodology}             \label{methods}

\input{methodology}

\section{Experimental Validation}        \label{results}

\input{results}

\section{Conclusion}
\label{conclusion}
\input{conclusion}



\bibliographystyle{IEEEtran}
\bibliography{references}

\end{document}

%% file: introduction.tex
The relentless scaling of integrated circuit (IC) complexity, coupled with the deceleration of Moore's Law and the emergence of heterogeneous architectures such as 3D stacking and chiplet-based designs, has placed unprecedented demands on electronic design automation (EDA) toolchains \cite{chen2023ml_ic_design_survey}. Modern chip design flows, spanning specification, register-transfer level (RTL) coding, logic synthesis, technology mapping, and physical design, remain heavily reliant on manual expertise, making them time-consuming, error-prone, and increasingly misaligned with accelerating time-to-market pressures \cite{xu2024llm_aided_hw_design_automation}. As a result, there is a pressing need for intelligent automation that can replace manual intervention across multiple stages of the IC design pipeline.

Recent breakthroughs in LLM have catalyzed a paradigm shift toward artificial intelligence (AI)-driven hardware design \cite{he2025llms_for_eda_future_or_mirage, chen2024dawn_ai_native_eda}. Since hardware description languages (HDLs) such as Verilog and VHDL are inherently textual, LLMs trained on code corpora have shown a natural affinity for HDL generation. Early efforts, such as DAVE \cite{pearce2020dave}, VeriGen \cite{thakur2024verigen}, and ChipGPT \cite{chang2023chipgpt} established the feasibility of generating Verilog from natural language, while Chip-Chat \cite{blocklove2023chipchat} produced the first fully AI-generated tapeout. Subsequent works refined this capability through fine-tuning on curated datasets (RTLCoder \cite{liu2024rtlcoder}), iterative simulator feedback loops (AutoChip \cite{thakur2024autochip}), and multi-level code summarization (CodeV \cite{zhao2024codev}). More recently, agentic frameworks such as ChatEDA \cite{he2024chateda}, and VerilogCoder \cite{ho2025verilogcoder} have extended LLM-based automation to multi-step design workflows involving task decomposition, tool invocation, and iterative refinement. Commercial platforms Synopsys.ai Copilot \cite{synopsys2023copilot}, Cadence JedAI \cite{cadence_jedai}, and Nvidia ChipNeMo \cite{liu2023chipnemo} further underscore the industry's conviction that LLM-assisted EDA is commercially viable.

Despite this rapid progress, existing AI-driven EDA tools suffer from two key limitations. First, all current LLM-based frameworks \cite{thakur2024verigen,
chang2023chipgpt, blocklove2023chipchat, liu2024rtlcoder,
thakur2024autochip, zhao2024codev, he2024chateda, ho2025verilogcoder}
terminate at the behavioral RTL stage and do not perform logic synthesis. The generated HDL must therefore be passed to conventional synthesis tools (e.g., Yosys, Synopsys Design Compiler) for gate-level netlist generation, technology mapping, and PDK compliance, leaving a significant portion of the design flow unautomated. Second, the security dimension, particularly side-channel resistance remains unaddressed. Recent efforts such as SecV \cite{fan2025secv} and SoCureLLM \cite{tarek2024socurellm} consider only CWE-level vulnerabilities at the RTL stage, with Wang et al.\cite{wang2024llms_chip_design_security} reporting that approximately 60\% of LLM-generated designs remain CWE-prone. Crucially, none of these works incorporate masking countermeasures such as threshold implementations (TI) \cite{nikova2006threshold_implementations}, \cite{ti_og} or domain-oriented masking (DOM) \cite{gross2016dom}, which are essential for protecting cryptographic hardware against differential power analysis (DPA) \cite{kocher1999dpa} like side-channel attacks (SCA). Out of all the aforementioned works, only \cite{netlist_whisperer} addresses the feasibility of generating side-channel resistant HDLs using LLMs. However, they finetune the target LLMs instead of inferring purely based on a Retrieval-Augmented Generated (RAG) knowledge base.  While deterministic tools like AGEMA \cite{knichel2022agema} can transform pre-existing netlists into masked variants, they lack any AI component and presuppose a manually synthesized, functionally correct design as input.

To address these limitations, we present \textbf{\textit{SynForge}}, an agentic AI-powered EDA tool that extends LLM-based hardware design beyond behavioral HDL generation to the synthesis stage, while simultaneously embedding side-channel security into the design flow. SynForge produces two classes of gate-level output: \textit{generic netlists} composed of technology-independent primitives, and \textit{technology-mapped netlists} targeting contemporary open-source PDKs such as SkyWater 130nm PDK \cite{skywater_open_source_pdk}. To
the best of our knowledge, this is the first AI-driven tool to automate the synthesis stage of IC design. Security awareness is realized through a retrieval augmented generation (RAG) \cite{lewis2020rag} knowledge base curated for side-channel-resistant design, comprising threshold implementation reference templates and share-constraint specifications. The tool employs a multi-agent pipeline with three specialized agents (i)~a \textit{generic gate-level netlist synthesis agent} for behavioral-to-structural translation, (ii)~a \textit{technology-mapping synthesis agent} for PDK-compliant cell binding, (iii)~a \textit{metadata generation agent} for generating design-specific metadata, operating within an iterative generate, check, and refine loop that validates the candidate netlists for structural correctness, masking compliance, and technology compatibility. 
The principal contributions of this work are:
\begin{enumerate}[leftmargin=*]
    \item[] \circled{1} We introduce SynForge, the first reported AI-powered EDA tool that extends
    LLM-based hardware design from behavioral HDL to gate-level synthesis,
    producing both generic and technology-mapped netlists targeting
    open-source PDKs, a stage that no prior LLM-based tool
    \cite{thakur2024verigen, chang2023chipgpt, liu2024rtlcoder,
    thakur2024autochip, he2024chateda, ho2025verilogcoder} has automated.

    \item[] \circled{2} We integrate side-channel countermeasures directly into the AI-driven design flow via a curated RAG knowledge base and multi-agent
    pipeline, enabling the generation of masking-compliant netlists, absent in all prior
    LLM-based EDA tools.

    \item[] \circled{3} We design a modular agentic architecture with domain-specialized
    agents, collaborating through an iterative
    generate--check--refine loop that enforces structural correctness, security, and
    technology correctness at each stage.

    \item[] \circled{4} We demonstrate that RAG-based agent outputs combined with intermediate constraint validation substantially reduce hallucination,
    yielding practically deployable netlists rather than merely
    syntactically plausible HDL.
\end{enumerate}

%% file: background.tex
\subsection{\textbf{Agentic AI for Electronic Design Automation}}
\label{subsec:agentic}

\noindent Conventional EDA flows rely on deterministic, manually orchestrated tool invocations that scale poorly with rising design complexity. Agentic AI departs from this model by positioning an LLM as a \emph{closed-loop cognitive controller} that autonomously interleaves natural-language reasoning with tool-grounded execution~\cite{Yao2023ReAct}. At iteration~$t$, the agent maintains a state $s_t = (q, m_t, o_{1:t-1})$, where $q$ denotes the design query, $m_t$ is the evolving working memory, and $o_{1:t-1}$ represents prior observations returned by external tools such as HDL parsers, synthesizers, equivalence checkers, and library validators. The agent selects an action $a_t \in \mathcal{A} = \{\textsc{Retrieve},\;\textsc{Plan},\;\textsc{Generate},\;\textsc{Verify},\;\textsc{Repair},\;\textsc{Stop}\},$
receives observation~$o_t$, and updates memory via $m_{t+1} = \mathcal{U}(m_t, a_t, o_t)$. This formulation transforms the LLM from a single-pass generator into a \emph{constrained decision-maker} grounded by tool-mediated evidence. 
A monolithic-agent system delegates tasks by factorizing the global policy into $M$ steps $\{\pi_i\}_{i=1}^{M}$. Such steps include orchestration, retrieval, context analysis, generation, validation, and refinement. A single agent switches between the roles to perform the aforementioned tasks. 
An \emph{orchestrator} composes partial outputs $\{z_i\}$ into a global design state~$S$ and selects the next role. Recent EDA systems such as ChatEDA~\cite{wu2024chateda} and VerilogCoder~\cite{ho2025verilogcoder} have validated that such tool-augmented, feedback-driven agentic flows substantially outperform one-shot generation for complex hardware-design tasks.

\subsection{\textbf{Retrieval-Augmented Generation}}
\label{subsec:rag}

\noindent Purely parametric LLMs encode design knowledge implicitly within their weights, rendering them susceptible to \emph{structural hallucinations}---syntactically plausible but functionally incorrect hardware descriptions. RAG mitigates this by coupling the generator with a non-parametric external memory. Given a knowledge corpus $\mathcal{D} = \{d_i\}_{i=1}^{N}$ and query~$x$, a dense retriever encodes the query and each document into a shared latent space via learned embedding functions $\phi_q(\cdot)$~(query encoder) and $\phi_d(\cdot)$~(document encoder), computes pairwise similarity scores $s_i = \mathrm{sim}\!\bigl(\phi_q(x),\;\phi_d(d_i)\bigr)$, where $\mathrm{sim}(\cdot,\cdot)$ denotes cosine similarity, and returns the top-$k$ evidence set~$\mathcal{R}_k(x)$. The generator then conditions on both the query and retrieved evidence:
$    p(y \mid x, \mathcal{D})
    \;\approx\;
    \sum_{z \in \mathcal{R}_k(x)}
    p_{\eta}(z \mid x)\; p_{\theta}(y \mid x, z),
$
where $p_{\eta}$ is the retriever-induced relevance distribution and $p_{\theta}$ the conditional generator. The principal advantage of EDA is that the knowledge base can be updated without re-training the LLM.
We generalize the retrieval score as
$    s_i =
    \sum_{v \in \mathcal{V}}
    \omega_v \;
    \mathrm{sim}\!\bigl(\phi_v(x),\;\phi_v(d_i)\bigr),
$
where $\mathcal{V}$ denotes the set of retrieval views and $\omega_v$ are importance weights. 
A hypothetical document embedding (HyDE)~\cite{Gao2022HyDE} first generates a hypothetical structural description $\hat{d} = G_{\theta}(x)$ whose embedding replaces the query embedding. In SynForge, we adopt module-level retrieval granularity augmented with metadata-level retrieval across four views (behavioral HDL, structural netlist, $.json$, $.xml$) to balance contextual coherence and retrieval precision.

\subsection{\textbf{Logic Synthesis and Technology Mapping}}
\label{subsec:synthesis}

\noindent Logic synthesis bridges behavioral descriptions and physical implementations
Given an RTL design~$R$, technology-independent optimization rewrites~$R$ into a Boolean network $G=(V,E)$ via algebraic transformations~\cite{DeMicheli1994Synthesis}, and technology mapping subsequently covers feasible subgraphs of~$G$ with cells from a target library~$\mathcal{L}$, yielding a mapped netlist~$N$:
$    N^{\star}
    =
    \arg\min_{N \in \mathcal{N}(\mathcal{L})}\; J(N)
    \quad
    \text{s.t.}
    \quad
    V_{\mathrm{eq}}(R, N) = 1,
    \label{eq:synthesis}
$
where $J(N)$ captures area, delay, and power, and $V_{\mathrm{eq}}$ denotes functional equivalence. 
Since an LLM-based generator may violate structural and technological constraints that conventional tools enforce implicitly, we augment the problem with explicit legality predicates that a candidate netlist~$N$ must jointly satisfy:
$
    V_{\mathrm{syn}}(N) = 1, \quad
    V_{\mathrm{eq}}(R, N) = 1, \quad
    V_{\mathrm{lib}}(N, \mathcal{L}) = 1,
    \label{eq:predicates_basic}
$
where $V_{\mathrm{syn}}$ checks syntactic well-formedness and $V_{\mathrm{lib}}$ checks legality with respect to the target library.

\begin{figure*}[t]
    \centering
    \includegraphics[width=0.85\linewidth]{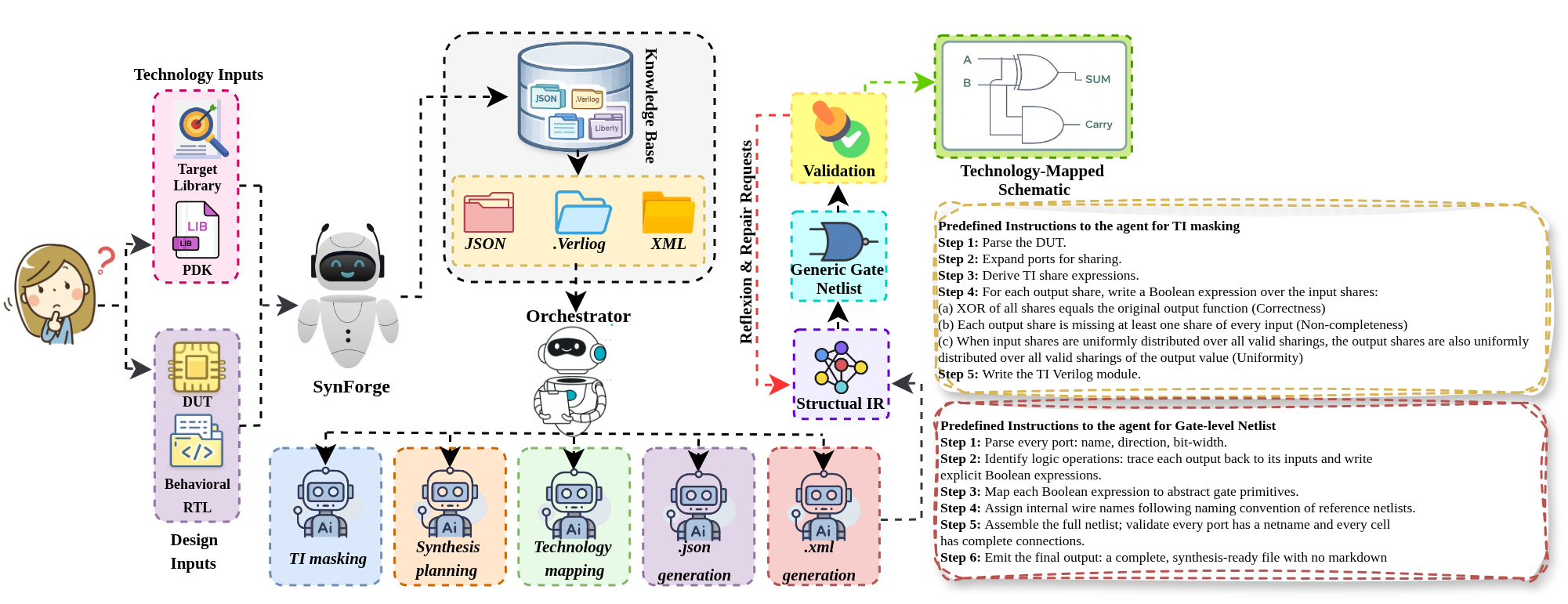}
    \caption{Overview of SynForge framework}
    \label{fig:monolithic_block}
\end{figure*}

%% file: methodology.tex
SynForge is an HDL synthesis tool that leverages a RAG knowledge base comprising behavioral HDLs, gate-level netlists, JSON and XML metadata files, and the standard cell library of the target PDK. The JSON and XML files serve as intermediate representations (IR) of the design, encoding the physical connectivity and logic structure necessary for synthesis. Taking the behavioral HDL of the DUT as input, SynForge operates in two phases: the first generates a TI-masked variant of the HDL, and the second produces two gate-level netlists: a generic netlist and a technology-mapped netlist. The generic netlist is the technology-independent abstraction of the DUT, equivalent to the RTL Intermediate Language (RTLIL)~\cite{yosys}, wherein high-level constructs such as \texttt{always} blocks are resolved into flip-flops, multiplexers, and combinational logic. The technology-mapped netlist further maps this abstraction to physical standard cells of the target PDK. Alongside the netlists, SynForge generates the corresponding \texttt{.json} and \texttt{.xml} metadata files, which carry supplementary physical information about the standard cells used. The overall tool structure and the predefined instructions for each generation stage are illustrated in Fig.~\ref{fig:monolithic_block}.


\begin{figure}[h!]
\centering
\scalebox{0.8}{
\begin{tikzpicture}
  \node[anchor=text, text width=\columnwidth-.3cm, draw, rounded corners, 
        line width=1pt, fill=white, inner sep=1.3mm] (big) {%
\begin{lstlisting}[
      basicstyle=\ttfamily\scriptsize,
      backgroundcolor=\color{white},
      numbers=none,
      breaklines=true,
      columns=fullflexible,
      keepspaces=true,
      mathescape=false,
      literate={<}{{\textless}}1 {>}{{\textgreater}}1 {_}{{\textunderscore}}1
    ]
{"modules": {
    "<module_name>": {
      "attributes": {
        "top": <bitmask>,
        "src": <source_location>},
      "ports": {
        "<port_name>": {
          "direction": <input | output>,
          "bits": [ <bit_ids> ]},
        ...},
      "cells": {
        "<cell_id>": {
          "hide_name": <0 | 1>,
          "type": <cell_type>,
          "parameters": { ... },
          "attributes": { ... },
          "port_directions": {
            "<pin>": <input | output>,
            ...
          },
          "connections": {
            "<pin>": [ <bit_ids> ],
            ... }},...},
      "netnames": {
        "<net_name>": {
          "hide_name": <0 | 1>,
          "bits": [ <bit_ids> ],
          "attributes": {
            "src": <source_location>
          }},...}}}}
\end{lstlisting}%
  };
  \node[draw, rounded corners, line width=.5pt, fill=yellow!40, 
        anchor=west, xshift=5mm] (small) at (big.north west) 
        {\textbf{\textit{JSON Template}}};
\end{tikzpicture}}
\caption{A typical \texttt{.json} template of a 2-input AND gate}
\label{box:json_template}
\end{figure}


The RAG knowledge-based inference of our tool provides a zero-shot inference platform. An effective RAG knowledge base includes diverse examples to increase the variance of the database. This allows the AI model to draw grounded inferences and reduce biased outputs.
Additionally, for a multi-modality pipeline, such as SynForge, that generates five distinct structured files, there is a significant risk of stochastic inconsistency, leading to hallucinations and interleaved response patterns. We consider monolithic agentic systems as the backbone for our tool. 
A monolithic agentic system refers to an agentic environment where a single AI controller handles the entire task end-to-end, including the structure planning or orchestration, retrieval, content generation, reasoning, and finally validation. Here, a single AI agent handles everything inside a single tightly integrated model loop, rather than splitting responsibilities across multiple independent agents. Thus, all of the tasks are implicit behaviours within one system, coordinated through prompting, memory, and iterative inference. Instead of an external orchestrator agent, the monolithic agent implicitly decomposes the task, coordinates the tasks, and iteratively combines the outputs.
 In practice, monolithic agentic systems have less coordination overhead and are faster than multi-agent systems, but can become slow and exhibit symptoms of missing out some queries when the task is long, complex, or highly specialized.  Thus, we construct an amalgamation of five individual monolithic agentic systems, each targeted to execute a specialized task.

\begin{figure}[h!]
\centering
\scalebox{0.8}{
\begin{tikzpicture}
  \node[anchor=text, text width=\columnwidth-.3cm, draw, rounded corners, 
        line width=1pt, fill=white, inner sep=1.3mm] (big) {%
\begin{lstlisting}[
      basicstyle=\ttfamily\scriptsize,
      backgroundcolor=\color{white},
      numbers=none,
      breaklines=true,
      columns=fullflexible,
      keepspaces=true,
      mathescape=false,
      literate={<}{{\textless}}1 {>}{{\textgreater}}1 {_}{{\textunderscore}}1
    ]
<netlist>
 <modules>
  <module name="<module_name>">
    <attributes>
      <top> <bitmask> </top>
      <src> <source_location> </src>
    </attributes>
    <ports>
      <port name="<port_name>">
        <direction> <input | output> </direction>
        <bits> <bit_ids> </bits>
      </port>
      ...
    </ports>
    <cells>
      <cell name="<cell_id>">
        <hide_name> <0 | 1> </hide_name>
        <type> <cell_type> </type>
        <parameters> ... </parameters>
        <attributes> ... </attributes>
        <port_directions>
          <pin name="<pin>"> <input | output> </pin>
          ...
        </port_directions>
        <connections>
          <pin name="<pin>"> <bit_ids> </pin>
          ...
        </connections>
      </cell>
      ...
    </cells>
    <netnames>
      <net name="<net_name>">
        <hide_name> <0 | 1> </hide_name>
        <bits> <bit_ids> </bits>
        <attributes>
          <src> <source_location> </src>
        </attributes>
      </net>
      ...
    </netnames>
  </module>
 </modules>
</netlist>
\end{lstlisting}%
  };
  \node[draw, rounded corners, line width=.5pt, fill=pink!50, 
        anchor=west, xshift=5mm] (small) at (big.north west) 
        {\small \textbf{\textit{XML Template}}};
\end{tikzpicture}}
\caption{A typical \texttt{.xml} template of a 2-input AND gate}
\label{box:xml_template}
\end{figure}

\subsection{\textbf{Monolithic Agentic System Pipeline}}   \label{sec:monolithic}
Our monolithic agentic flow integrates retrieval, reasoning, and generation into a single agent, reducing coordination overhead and error propagation. Fig. ~\ref{fig:monolithic_block} portrays an overview of the monolithic agentic system. We use hypothetical documentation embeddings (HyDE) \cite{hyde} before the actual netlist or metadata generation, thereby enabling the AI agent to first generate a structural sketch or skeleton before producing the final output, thus improving structural consistency across the three file constructs, i.e. the $.v$, \texttt{.json}, and \texttt{.xml} constructs. The HyDE prompt serves as a latent IR, further reducing hallucinations in long HDL and metadata outputs and guiding retrieval or generation. The monolithic agent encapsulates the entire pipeline, encompassing retrieval and generation, into a single entity. An overview of our monolithic agentic system is presented in Algorithm~\ref {algo:monolithic}. 
The function $retrieve\_context()$ first gathers relevant documents from the four retrievers: RTL, behavioral, \texttt{.json}, and \texttt{.xml}, thus forming a multi-modal RAG context. The function $generate()$ then performs the core reasoning and synthesis: \circled{1} initially, it invokes HyDE to create a structural prior, \circled{2} then, it combines HyDE, RAG context, and task query to generate the netlist.

Another critical issue for large HDL netlists and metadata files (\texttt{.json}, \texttt{.xml}) is the frequent exceeding of the AI agents' token limits. Hence, we employ chunked generation, where the output is produced in segments and concatenated into the final compiled file. \textit{This design reduces inter-agent dependency and simplifies orchestration.} For the RAG knowledge base, we use ChromaDB, a lightweight, open-source vector database, to index text embeddings, meaning fast retrieval of top-k nearest neighbours. Since Verilog, \texttt{.json}, and \texttt{.xml} each have distinct syntactic constructs, we define format-specific instruction sets for each target file type, structured using a chain-of-thought (CoT) strategy \cite{chain_of_thought}. \textit{This guides the model toward synthesis-like reasoning rather than generic text generation.} The agent retrieves the most relevant embeddings via the appropriate retriever, consolidates them into a unified context, and generates the target file. Post-generation, each file undergoes syntax validation and any detected error is fed directly back to the agent, which regenerates only the erroneous portion rather than the full file, conserving output tokens. This self-correction strategy, where the model iteratively improves through its own error feedback without weight updates, follows the \textit{Reflexion} paradigm \cite{shinn2023reflexion}, functioning as a form of verbal reinforcement learning for the LLM. The Reflexion mechanism is very elegantly used in \cite{rtl_agent}, where the authors maneuver the technique to regenerate the entire target HDL modules by feeding the functional simulation outputs to the AI agent, if the generated HDL module fails the functional test. However, the most significant advantage of SynForge is its surgical correction strategy. SynForge's approach of extracting the exact error, passing only that error and the faulty segment back to the model, fixing solely that portion, and then stitching the fix back into the preserved correct parts is fundamentally more token-efficient and less error-prone for large files.



\begin{algorithm}[t]
\caption{\textbf{\emph{\\Monolithic RAG-Based Gate-level Netlist Generation}}}
\label{algo:monolithic}
\begin{algorithmic}[1]
\scriptsize{
\REQUIRE DUT HDL file $D$, Hardware Library $\mathcal{L}$
\ENSURE Netlist $V$, JSON $J$, XML $X$

\STATE Initialize embedding model and LLM
\STATE Load $\mathcal{L}$ and split into chunks
\STATE Convert chunks into vector database $\mathcal{DB}$
\STATE Create retrievers $\mathcal{R}_{net}, \mathcal{R}_{beh}, \mathcal{R}_{json}, \mathcal{R}_{xml}$
\STATE Read DUT file $D$
\STATE Construct queries $Q_{net}$, $Q_j$, $Q_x$

\medskip
\STATE \textbf{// Retrieve Context}
\STATE $\mathcal{C} \leftarrow \mathcal{R}_{beh}(Q_v) \cup \mathcal{R}_{net}(Q_{net}) \cup \mathcal{R}_{json}(Q_j) \cup \mathcal{R}_{xml}(Q_x)$

\medskip
\STATE \textbf{// Generate Outputs}
\FOR{each format $f \in \{v, json, xml\}$}
    \STATE Select query $Q_f$
    \STATE $H \leftarrow \mathrm{LLM}(\mathrm{HyDE}(Q_f))$ \COMMENT{Structural prior}
    \STATE $P \leftarrow [H, \mathcal{C}, Q_f]$ \COMMENT{Construct prompt}
    \STATE Estimate number of chunks $k$
    \IF{$k > 1$}
        \FOR{$i = 1$ \TO $k$}
            \STATE $O_i \leftarrow \mathrm{LLM}(\mathrm{ChunkPrompt}(P, i, k))$
        \ENDFOR
        \STATE $O \leftarrow \bigcup_{i} O_i$
    \ELSE
        \STATE $O \leftarrow \mathrm{LLM}(P)$
    \ENDIF
    \STATE Save $O$ to file
\ENDFOR

\RETURN $V, J, X$}
\end{algorithmic}
\end{algorithm}

%% file: results.tex
\begin{figure}
    \centering
    \scalebox{0.6}{
    \includegraphics[width=0.9\linewidth]{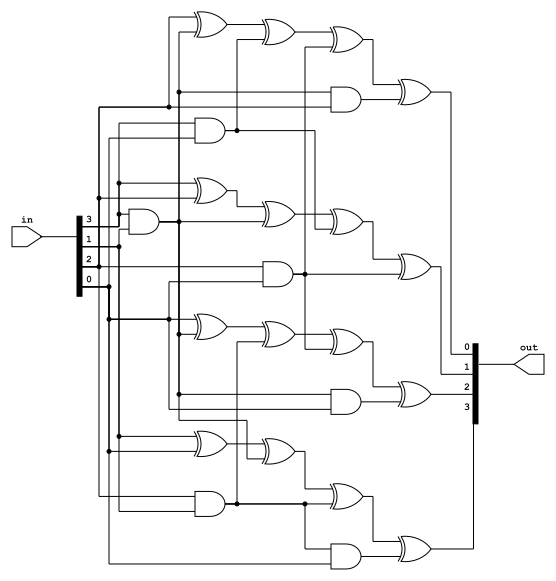}}
    \caption{Synthesized gate-level schematic of the GF\_INV\_4 module}
    \label{fig:gf_inv_4_schematic}
\end{figure}

In this section, we showcase the validation of our proposed tool. The HDL examples in our RAG knowledge-base are constructed using $HDLBits$ \cite{hdlbits} problem sets and manually coded modules. The generic netlists, technology-mapped netlists, and $.json$ metadata of the HDL modules in the RAG knowledge-base are generated using Yosys \cite{yosys}. As a proof-of-concept, we target the hardware module of the substitution box (SBOX) of a $128$-bit Advanced Encryption Standard (AES) block cipher. The SBOX module comprises of several submodules, out of which the most tricky to implement are the Galois Field Inverters and the multiplication units. 
\begin{figure}[h!]
\centering
\scalebox{0.8}{
\begin{tikzpicture}
  \node[anchor=text, text width=\columnwidth-.3cm, draw, rounded corners, 
        line width=1pt, fill=white, inner sep=1.3mm] (big) {%
\begin{lstlisting}[
      basicstyle=\ttfamily\scriptsize,
      backgroundcolor=\color{white},
      numbers=none,
      breaklines=true,
      columns=fullflexible,
      keepspaces=true,
      mathescape=false,
      literate={<}{{\textless}}1 {>}{{\textgreater}}1 {_}{{\textunderscore}}1
    ]
module GF_INV_4(in, out);
  input [3:0] in;
  output [3:0] out;
  wire w_i3_i1, w_i2_i1, w_i2_i0, w_i3_i0, w_i3_i2;
  wire w_i2_i1_i0, w_i3_i1_i0, w_i3_i2_i0, w_i3_i2_i1;
  wire _xor0_w, _xor1_w, _xor2_w;
  wire _xor3_w, _xor4_w, _xor5_w;
  wire _xor6_w, _xor7_w, _xor8_w;
  wire _xor9_w, _xor10_w, _xor11_w;
  $_AND_ AND_0 (.A(in[3]),.B(in[1]),.Y(w_i3_i1));
  $_AND_ AND_1 (.A(in[2]),.B(in[1]),.Y(w_i2_i1));
  $_AND_ AND_2 (.A(in[2]),.B(in[0]),.Y(w_i2_i0));
  $_AND_ AND_3 (.A(in[3]),.B(in[0]),.Y(w_i3_i0));
  $_AND_ AND_4 (.A(in[3]),.B(in[2]),.Y(w_i3_i2));
  $_AND_ AND_5 (.A(w_i2_i1),.B(in[0]),.Y(w_i2_i1_i0));
  $_AND_ AND_6 (.A(w_i3_i1),.B(in[0]),.Y(w_i3_i1_i0));
  $_AND_ AND_7 (.A(w_i3_i2),.B(in[0]),.Y(w_i3_i2_i0));
  $_AND_ AND_8 (.A(w_i3_i2),.B(in[1]),.Y(w_i3_i2_i1));
  $_XOR_ XOR_OUT3_0 (.A(in[1]),.B(in[0]),.Y(_xor0_w));
  $_XOR_ XOR_OUT3_1 (.A(_xor0_w),.B(w_i3_i1),.Y(_xor1_w));
  $_XOR_ XOR_OUT3_2 (.A(_xor1_w),.B(w_i2_i1),.Y(_xor2_w));
  $_XOR_ XOR_OUT3_3 (.A(_xor2_w),.B(w_i2_i1_i0),.Y(out[3];
  $_XOR_ XOR_OUT2_0 (.A(in[0]),.B(w_i3_i1),.Y(_xor3_w));
  $_XOR_ XOR_OUT2_1 (.A(_xor3_w),.B(w_i2_i1),.Y(_xor4_w));
  $_XOR_ XOR_OUT2_2 (.A(_xor4_w),.B(w_i2_i0),.Y(_xor5_w));
  $_XOR_ XOR_OUT2_3 (.A(_xor5_w),.B(w_i3_i1_i0),.Y(out[2];
  $_XOR_ XOR_OUT1_0 (.A(in[3]),.B(in[2]),.Y(_xor6_w));
  $_XOR_ XOR_OUT1_1 (.A(_xor6_w),.B(w_i3_i1),.Y(_xor7_w));
  $_XOR_ XOR_OUT1_2 (.A(_xor7_w),.B(w_i3_i0),.Y(_xor8_w));
  $_XOR_ XOR_OUT1_3 (.A(_xor8_w),.B(w_i3_i2_i0),.Y(out[1];
  $_XOR_ XOR_OUT0_0 (.A(in[2]),.B(w_i3_i1),.Y(_xor9_w));
  $_XOR_ XOR_OUT0_1 (.A(_xor9_w),.B(w_i3_i0),.Y(_xor10_w;
  $_XOR_ XOR_OUT0_2 (.A(_xor10_w),.B(w_i2_i0),.Y(_xor11_w;
  $_XOR_ XOR_OUT0_3 (.A(_xor11_w),.B(w_i3_i2_i1),.Y(out[0]));
endmodule
\end{lstlisting}%
  };
  \node[draw, rounded corners, line width=.5pt, fill=blue!20, 
        anchor=west, xshift=5mm] (small) at (big.north west) 
        {\small \textbf{\textit{Generic Gate-level Netlist of GF\_INV\_4}}};
\end{tikzpicture}}
\caption{The generic gate-level netlist of GF\_INV\_4 module generated by SynForge}
\label{box:gf_inv_4_v}
\end{figure}
Our target LLM agents are $Gemini-2.5-flash$, $Gemini-2.5-pro$, and $GPT-5-mini$. We perform our experiments in two phases: first we generate a masked version of the DUT and provide the unmasked HDL to the AI agent. Then, in the second phase, we provide the masked HDL to the AI agent and instruct it to generate the corresponding generic gate-level netlist, which is a technology-independent structural representation. This provides an abstract overview of the netlist and its components at the gate-level. This netlist is not tied to any specific standard cell library. Fig. ~\ref{box:gf_inv_4_v} shows an example of a generic gate-level netlist of the module $GF\_INV\_4$ generated by our tool SynForge. This variant of a netlist is normally generated post-elaboration in typical synthesis tools, thus establishing the logical connectivity independent of timing and area constraints. The respective gate-level schematic of the module $GF\_INV\_4$ is displayed in Fig. ~\ref{fig:gf_inv_4_schematic}. The corresponding technology-mapped netlist is generated in the next step, along with the DUT's \texttt{.json} and \texttt{.xml} metadata.

We rank the integrity of our tool based on the following performance metrics: design accuracy, prompt efficiency, and human verification. 
Since SynForge purely draws inference from the RAG knowledge base, without any finetuning on the specific dataset, there is a considerable chance of hallucinations. However, our curated RAG knowledge base has a wide variety of module definitions as examples, thus grounding the tool inference further. The versatility of the knowledge base increases the variance of the examples, thus reducing the bias of the LLM agents. We present an interactive input/output session for generating gate-level netlists in the \textbf{\textit{ChatBox: Gate-level Netlist}}.  We present a detailed comparative analysis of SynForge with the prevalent tools in Table~\ref{tab:comp_analysis}. SynForge is contested with the contemporary tools proposed in \cite{BasuRoy2025NetlistWhisperer}, \cite{knichel2022agema}, and \cite{llm4pqc}, because these tools work in the paradigm of RTL synthesis. Netlist Whisperer \cite{BasuRoy2025NetlistWhisperer} requires fine-tuning GPT-3 on curated datasets and achieves 44\% leakage detection precision. It uses a two-phase pre-silicon flow where Ada classifies leaky nets, and Curie generates DOM-protected HDL. In contrast, our work does not require any finetuning and produces a full RTL2Synth artifact suite rather than just a protected netlist. On the other hand, AGEMA \cite{knichel2022agema} is a C++ based engine that automatically generates masked hardware netlists, relying on specific annotations of input/output ports and working on top of a pre-synthesized flattened netlist. While AGEMA offers provable PINI-based security, it is entirely deterministic, requires the designer to pre-synthesize and annotate the design, and produces no metadata or technology files. Our approach, on the contrary, works directly from behavioral RTL. LLM4PQC \cite{llm4pqc} addresses the conversion of Post-Quantum Cryptography (PQC) reference C codes to HLS-ready specifications, targeting accelerated PQC hardware development, not SCA protection. Nonetheless, the most significant overall differentiator of SynForge, with respect to the prevalent tools, is the end-to-end RTL2Synth coverage. No contemporary work takes an unmasked behavioral design all the way through TI transformation, generic synthesis, technology mapping, and metadata generation in a single automated pipeline.

\begin{table*}[t!]
\caption{Comparative analysis of the state-of-the-art tools versus SynForge}
\label{tab:comp_analysis}
\centering
\scriptsize{
\begin{tabular}{|
>{\columncolor[HTML]{FFFFFF}}c |
>{\columncolor[HTML]{FFFFFF}}c |
>{\columncolor[HTML]{FFFFFF}}c |
>{\columncolor[HTML]{FFFFFF}}c |
>{\columncolor[HTML]{FFFFFF}}c |}
\hline
{\color[HTML]{000000} \textbf{Property}} & {\color[HTML]{000000} \textbf{\cite{netlist_whisperer}}} & {\color[HTML]{000000} \textbf{\cite{knichel2022agema}}} & {\color[HTML]{000000} \textbf{\cite{llm4pqc}}} & {\color[HTML]{000000} \textbf{\textcolor{red}{SynForge}}} \\ \hline
{\color[HTML]{000000} \textbf{Core approach}} & {\color[HTML]{000000} \begin{tabular}[c]{@{}c@{}}Fine-tuned GPT-3 \\ (Ada/Curie) for leakage \\ classification + DOM-masked\\  HDL generation\end{tabular}} & {\color[HTML]{000000} \begin{tabular}[c]{@{}c@{}}C++ rule engine with ROBDDs \\ and ABC library\end{tabular}} & {\color[HTML]{000000} \begin{tabular}[c]{@{}c@{}}Agentic LLM pipeline (GPT-5.2); \\ iterative C to HLS-C refactoring \\ with synthesis feedback\end{tabular}} & {\color[HTML]{000000} \begin{tabular}[c]{@{}c@{}}Agentic-LLM+RAG+\\HyDE+CoT pipeline\\ Reflexion retry loop\end{tabular}} \\ \hline
{\color[HTML]{000000} \textbf{LLM usage}} & {\color[HTML]{000000} Fine-tuning required} & {\color[HTML]{000000} None, uses deterministic inference} & {\color[HTML]{000000} Prompting + feedback loop} & {\color[HTML]{000000} \begin{tabular}[c]{@{}c@{}}Zero finetuning; Prompt \\ Engineering + RAG\end{tabular}} \\ \hline
{\color[HTML]{000000} \textbf{\begin{tabular}[c]{@{}c@{}}RAG \\ knowledge base\end{tabular}}} & {\color[HTML]{000000} None} & {\color[HTML]{000000} None} & {\color[HTML]{000000} Partial, in-context examples} & {\color[HTML]{000000} \begin{tabular}[c]{@{}c@{}}Multi-retriever vector DB \\ (RTL, tech-mapped, library)\end{tabular}} \\ \hline
{\color[HTML]{000000} \textbf{Security goal}} & {\color[HTML]{000000} \begin{tabular}[c]{@{}c@{}}SCA leakage detection + \\ DOM-masked HDL generation\end{tabular}} & {\color[HTML]{000000} \begin{tabular}[c]{@{}c@{}}Masking (arbitrary order, \\ PINI-based composability)\end{tabular}} & {\color[HTML]{000000} \begin{tabular}[c]{@{}c@{}}PQC hardware acceleration \\ (not a security countermeasure)\end{tabular}} & {\color[HTML]{000000} \begin{tabular}[c]{@{}c@{}}TI provable SCA \\ resistance at first order\end{tabular}} \\ \hline
{\color[HTML]{000000} \textbf{Input format}} & {\color[HTML]{000000} Gate-level netlist (Verilog)} & {\color[HTML]{000000} \begin{tabular}[c]{@{}c@{}}Synthesized gate-level netlist \\ (flattened Verilog)\end{tabular}} & {\color[HTML]{000000} C / C++ reference code} & {\color[HTML]{000000} Behavioral / RTL Verilog HDL} \\ \hline
{\color[HTML]{000000} \textbf{Output format}} & {\color[HTML]{000000} Masked gate-level netlist} & {\color[HTML]{000000} Masked gate-level netlist} & {\color[HTML]{000000} HLS-ready C code} & {\color[HTML]{000000} Multimodal formats} \\ \hline
{\color[HTML]{000000} \textbf{\begin{tabular}[c]{@{}c@{}}RTL2Synth \\ flow coverage\end{tabular}}} & {\color[HTML]{000000} Partial: netlist only} & {\color[HTML]{000000} Partial: netlist only} & {\color[HTML]{000000} Partial: HLS to RTL} & {\color[HTML]{000000} \begin{tabular}[c]{@{}c@{}}Full: TI HDL to generic \\ netlist to tech-mapped \\ netlist to metadata\end{tabular}} \\ \hline
{\color[HTML]{000000} \textbf{PDK support}} & {\color[HTML]{000000} Not mentioned} & {\color[HTML]{000000} \begin{tabular}[c]{@{}c@{}}Requires cell \\ library annotation\end{tabular}} & {\color[HTML]{000000} None} & {\color[HTML]{000000} \begin{tabular}[c]{@{}c@{}}SkyWater 130nm \\ (extensible via RAG library)\end{tabular}} \\ \hline
{\color[HTML]{000000} \textbf{\begin{tabular}[c]{@{}c@{}}Requires expert\\  in loop\end{tabular}}} & {\color[HTML]{000000} \begin{tabular}[c]{@{}c@{}}Partial: fine-tuning \\ expertise needed\end{tabular}} & {\color[HTML]{000000} \begin{tabular}[c]{@{}c@{}}Partial: port \\ annotation required\end{tabular}} & {\color[HTML]{000000} \begin{tabular}[c]{@{}c@{}}Partial: human-in-loop\\  for design space\end{tabular}} & {\color[HTML]{000000} \begin{tabular}[c]{@{}c@{}}No: fully automated \\ from unmasked HDL\end{tabular}} \\ \hline
{\color[HTML]{000000} \textbf{\begin{tabular}[c]{@{}c@{}}Multi-model / \\ extensible LLM\end{tabular}}} & {\color[HTML]{000000} GPT-3 specific} & {\color[HTML]{000000} LLM not used} & {\color[HTML]{000000} GPT-5.2 specific} & {\color[HTML]{000000} \begin{tabular}[c]{@{}c@{}}OpenAI or Gemini \\ interchangeable\end{tabular}} \\ \hline
{\color[HTML]{000000} \textbf{Main limitation}} & {\color[HTML]{000000} \begin{tabular}[c]{@{}c@{}}44\% precision on leakage; \\ DOM only; requires \\ fine-tuning dataset\end{tabular}} & {\color[HTML]{000000} \begin{tabular}[c]{@{}c@{}}Requires pre-synthesized \\ flattened netlist; limited to \\ supported gadgets\end{tabular}} & {\color[HTML]{000000} \begin{tabular}[c]{@{}c@{}}Targets PQC C code only; \\ no SCA countermeasure\end{tabular}} & {\color[HTML]{000000} \begin{tabular}[c]{@{}c@{}}Structural TI check only \\ (no formal proof)\end{tabular}} \\ \hline
\end{tabular}}
\end{table*}

\myboxnew{\small \textbf{\textit{ChatBox: Gate-level Netlist}}}{orange!30}{white!10}{\scriptsize

\smallskip
\textbf{\textit{User:}} Synthesize the generic gate-level netlist for the following DUT from its behavioral HDL.

\vspace{2pt}
\texttt{module GF\_INV\_4(in, out);}\\
\texttt{~~input [3:0] in;}\\
\texttt{~~output [3:0] out;}\\
\texttt{~~assign out[3] = in[1] \^{} in[0] \^{} ...;}\\
\texttt{~~...}\\
\texttt{endmodule}

\vspace{6pt}
\textbf{SynForge:} Based on the behavioral HDL and retrieved reference templates, I will synthesize the generic gate-level netlist.

\vspace{2pt}
\textit{Step 1 --- Parsed ports:} \texttt{in[3:0]} (input, 4-bit), \texttt{out[3:0]} (output, 4-bit).

\textit{Step 2 --- Boolean expressions:}\\
$\texttt{out[3]} = \texttt{in[1]} \oplus \texttt{in[0]} \oplus (\texttt{in[3]} \cdot \texttt{in[1]}) \oplus (\texttt{in[2]} \cdot \texttt{in[1]}) \oplus (\texttt{in[2]} \cdot \texttt{in[1]} \cdot \texttt{in[0]})$\\
$\vdots$

\textit{Step 3 --- Gate mapping:} 9$\times$\texttt{\$\_AND\_}, 16$\times$\texttt{\$\_XOR\_}

\textit{Step 4 --- Wire assignment:} \texttt{w\_i3\_i1}, \texttt{w\_i2\_i1}, \texttt{\_xor0\_w}, ...

\vspace{2pt}
\textit{Generated netlist} (truncated):

\texttt{module GF\_INV\_4(in, out);}\\
\texttt{~~\$\_AND\_ AND\_0 (.A(in[3]),.B(in[1]),.Y(w\_i3\_i1));}\\
\texttt{~~\$\_XOR\_ XOR\_OUT3\_0 (.A(in[1]),.B(in[0]),.Y(\_xor0\_w));}\\
\texttt{~~...}\\
\texttt{endmodule}

\textit{Cell mapping:}\\
\texttt{\$\_AND\_} $\rightarrow$ \texttt{sky130\_fd\_sc\_hd\_\_and2\_1}\\
\texttt{\$\_XOR\_} $\rightarrow$ \texttt{sky130\_fd\_sc\_hd\_\_xor2\_1}

\vspace{2pt}
\textit{Generated netlist} (truncated):

\texttt{module GF\_INV\_4(in, out);}\\
\texttt{~~sky130\_fd\_sc\_hd\_\_and2\_1 AND\_0 (.A(in[3]),.B(in[1]),.X(w\_i3\_i1));}\\
\texttt{~~sky130\_fd\_sc\_hd\_\_xor2\_1 XOR\_0 (.A(in[1]),.B(in[0]),.X(\_xor0\_w));}\\
\texttt{~~...}\\
\texttt{endmodule}

}

%% file: conclusion.tex
In this work, we present SynForge, an agentic AI-powered EDA tool that spans the RTL-to-synthesis (RTL2Synth) segment of the IC design flow. While prevailing AI-driven EDA tools have either plateaued at RTL generation or are limited to producing gate-level netlists, SynForge advances the state-of-the-art by spanning a broader and more complete segment of the design pipeline. SynForge is a multi-modal tool comprising a network of five monolithic agentic AI systems, each independently responsible for generating the five output artifacts: a TI-masked behavioral HDL derived from an unmasked counterpart, a generic gate-level netlist, a technology-mapped gate-level netlist targeting the SkyWater 130nm PDK, and the corresponding intermediate representation files in \texttt{.json} and \texttt{.xml} formats. These outputs collectively cover the RTL2Synth flow. A key distinguishing feature of SynForge is its TI transformation capability, which introduces first-order SCA resistance into unprotected hardware designs without requiring manual masking expertise or pre-synthesized netlist inputs. The tool further incorporates RAG with HyDE-based retrieval, CoT prompting, and a Reflexion-based retry mechanism that feeds exact validation errors back to the model for targeted self-correction, reducing blind regeneration across attempts. We demonstrate the viability of SynForge by applying it to the hardware implementation of a cryptographic SBOX of a $128$-bit AES block cipher. Nonetheless, the current TI validation of SynForge operates at a structural level, relying on signal naming conventions and syntactic assignment analysis. The formal verification of the generated masked implementations using tools such as VerMI \cite{vermi}, Yosys EQY \cite{yosys}, and LLM-augmented formal reasoning remains an important future endeavor. Additionally, we plan to explore the scalability of SynForge by reducing the time to generate the masked designs and the netlists. Another important future aspect is to verify the SCA resistance of the generated designs using formal tools like VALIANT \cite{valiant} and expanding the RAG knowledge base to include rules for different target gadgets and composability.
